\documentclass[aps,prx,reprint,superscriptaddress,
  amsmath,amssymb,longbibliography,floatfix]{revtex4-2}

\usepackage[T1]{fontenc}
\usepackage{graphicx}
\usepackage{bm}
\usepackage{xcolor}
\usepackage{tikz}
\usetikzlibrary{arrows.meta,decorations.pathmorphing}
\usepackage{pgfplots}
\pgfplotsset{compat=1.18}
\usepackage{adjustbox}
\usepackage{hyperref}
\hypersetup{colorlinks=true,linkcolor=blue,citecolor=blue,urlcolor=blue,
  pdftitle={Online Neural Postselection of Fault-Tolerant Quantum Resources}}

\newif\ifdraftnotes
\draftnotestrue

\begin{document}
\raggedbottom

\title{Online Neural Postselection of Fault-Tolerant Quantum Resources}
\author{Hongkun Chen}
\email[Corresponding author: ]{hc3285@princeton.edu}
\affiliation{Department of Electrical and Computer Engineering,
Princeton University, Princeton, NJ 08544, USA}

\author{Grace M. Sommers}
\affiliation{Department of Physics, Princeton University, Princeton, NJ 08544, USA}
\affiliation{Department of Applied Physics, Yale University, New Haven, CT 06520, USA}
\affiliation{Yale Quantum Institute, Yale University, New Haven, CT 06520, USA}
\author{J. Wilson Staples}
\affiliation{Princeton Quantum Initiative, Princeton University, Princeton, NJ 08544, USA}
\author{Yifan F. Zhang}
\affiliation{Department of Electrical and Computer Engineering,
Princeton University, Princeton, NJ 08544, USA}
\date{\today}

\begin{abstract}
Postselection can suppress logical errors in quantum error-correcting codes.
Applying it to resource states before use allows rejected resources to be
prepared again without restarting the entire computation. However, selection
must then rely on incomplete detector records, making it challenging to
assess the quality of resource states.
We develop a general framework for scalable online postselection in
fault-tolerant quantum computation, in which a neural network is trained to
assess resource-state quality using only the partial detector record
available at the time of selection. When applied to surface codes, our
postselector substantially suppresses logical error rates. At moderate
physical error rates and modest postselection rates, postselected resource
states achieve performance comparable to perfect resource states, with the
residual logical error dominated by noisy teleportation. We further show
that postselection gains depend crucially on the spatiotemporal range of
the available detector record, and offer a physical interpretation through
statistical mechanics.
\end{abstract}

\maketitle

\begin{figure*}[t]
 \centering
 \includegraphics[width=\textwidth]{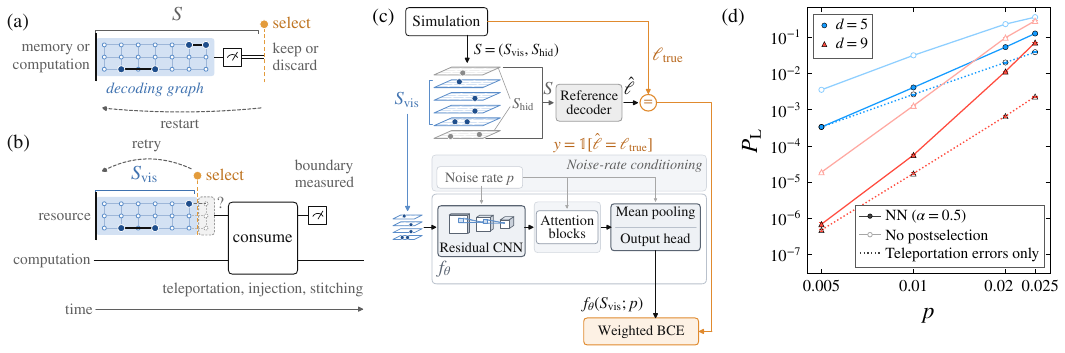}
\caption{(a)~Completed-shot postselection. After the full logical circuit
has been executed and read out, completed shots are postselected according
to decoding confidence estimated from the full detector record
$S$. A rejected run requires restarting the computation.
(b)~Online resource-state postselection based on the visible detector record
$S_{\mathrm{vis}}$, with boundary information still unresolved. Accepted
resources are used for teleportation, stitching in MBQC, or other
resource-state consumption operations.
(c)~Neural postselector training workflow for quantum resource states.
 Top: classical dataset generation. Circuit simulation produces
 $S=(S_{\mathrm{vis}},S_{\mathrm{hid}})$ and the true logical outcome
 $\ell_{\mathrm{true}}$. Agreement between the reference decoder's
 prediction $\hat\ell$ and the true logical outcome
 $\ell_{\mathrm{true}}$ defines the training label $y$.
 Bottom: neural network learner based on a residual CNN. The network produces
 a confidence score $f_\theta(S_{\mathrm{vis}};p)$, trained against $y$
 using weighted binary cross-entropy (BCE) loss. Attention blocks, which enhance nonlocal
 connections, and feature-wise linear modulation (FiLM) conditioning, which enables joint learning across
 different noise rates by conditioning on $p$, are optional.
(d)~Logical-error suppression by online postselection of spacetime
resources. We consider a $10d$-round quantum memory stitched from ten
$d\times d\times d$ chunks, for $d=5,9$ and $p=q=p_{\mathrm{readout}}$.
Each chunk is postselected by a trained online neural postselector at
acceptance rate $\alpha=50\%$ (solid lines, filled markers), compared
with no postselection (light solid lines, open markers). An ideal-resource
reference is subject to only teleportation errors, including faults at the
initial and final boundaries (dotted lines). 
At $p=0.005$, neural postselection reaches approximately $1.0$ and $1.45$ times the ideal-resource error rate for $d=5,9$.}
 \label{fig:overview}
\end{figure*}

\section{Introduction}
\label{sec:introduction}

Quantum error correction takes syndrome data by measuring a code, then tries to determine whether a logical flip happens~\cite{PhysRevA.52.R2493,PhysRevLett.77.793,gottesman1997stabilizercodesquantumerror,RevModPhys.87.307}. If one discards experiments with syndrome data that cannot be decoded with high confidence, commonly called \emph{postselection}, the logical error rate on the trials that are kept can decrease drastically~\cite{Lee2026,carty2026graphneuralpostselectionquantum,haug2026machinelearnedsyndromepostselectionreliable,dentelski2026neuralnetworkdecoderconfidence}. Historically, postselection had been considered as non-scalable: the probability an experiment is kept decreases exponentially in the system size. However, recent empirical \cite{mfyk-5j3x,staples2026scalablepostselectionquantumresources, hoyt2026decodermodelcompatibilityprovides, aydin2026softdecodingquantumldpc} and theoretical \cite{mfyk-5j3x,nh49-52y2} studies have found that even a constant postselection probability achieves significant gain -- in certain settings scaling with the code distance -- in logical error suppression. These results motivate a broader use of postselection in fault-tolerant quantum computation.

The most direct approach is end-to-end postselection of completed runs of a logical
circuit: the full detector record is then available, and a confidence
measure such as the logical gap can be evaluated directly~\cite{mfyk-5j3x,dentelski2026neuralnetworkdecoderconfidence,dincă2026errormitigationlogicalcircuits}. However, every rejected run must repeat the entire computation. An alternative is to postselect resource states before they are consumed, so that a rejected resource is prepared again without restarting the computation~\cite{Knill2005,2011763.2011764,PRXQuantum.5.010302,birchall2026macromuxscalablepostselectionhighthreshold,Chamberland_2019,Chamberland2020,tz8f-6xwk} (see Fig.~\ref{fig:overview}(b)). Postselection then becomes part of the computation itself, through resources consumed by teleportation~\cite{Gottesman1999}, magic-state injection~\cite{PhysRevA.71.022316,Li_2015,gidney2024magicstatecultivationgrowing}, or stitching to other blocks, as in measurement-based quantum computation (MBQC)~\cite{PhysRevLett.86.5188,PhysRevLett.98.190504,PhysRevResearch.2.033305,Bartolucci2023}. 
The practical value of such online postselection depends on how well the reliability of a resource can be estimated from the information available before its consumption, when the full detector record is not yet available~\cite{staples2026scalablepostselectionquantumresources,mehta2026practicalcostmagicstate}.

However, estimating this reliability is difficult. Judging whether decoding
succeeds ultimately requires knowing the logical value, but measuring the
logical operator would destroy the very information the resource is meant to
carry. The decision must instead rely on the partial detector record available
before consumption, which on its own does not determine the logical value.
The relevant quantity is thus the probability that decoding eventually
succeeds, given only this partial record. Computing it exactly requires
averaging over every way the remaining, unmeasured checks could turn out, a
number that grows exponentially with the number of such checks. Previous work
has addressed this with heuristic estimators, such as the partial gap of
Staples \textit{et al.}~\cite{staples2026scalablepostselectionquantumresources}, but no systematic method for this inference exists.

This work develops the missing systematic framework for scalable postselection.
Its core is a learning-based approach to evaluating the
confidence of a resource state. A neural network is trained on visible
detector records, with supervision provided by decoding outcomes from
complete records, enabling resource ranking without explicit enumeration of
hidden detectors. We apply this approach to
surface codes~\cite{Dennis_2002,PhysRevA.86.032324} in two settings, distinguished by how much syndrome data is
available at selection time: a single round, as in single-shot state
preparation, or $d$ rounds, as in fault-tolerant state preparation or the
preparation of spacetime resource blocks for measurement-based quantum
computation.

We find that neural postselection of three-dimensional cluster-state resources can bring the logical error rate of a quantum memory close to that obtained with ideal resource states.
Figure~\ref{fig:overview}(d) shows a $10d$-round quantum memory realized by
consuming ten resource states in sequence, each prepared with $d$ rounds of
syndrome measurement on a distance-$d$ surface code and each postselected at acceptance rate $\alpha=50\%$.
At the lowest physical error rate studied, the memory logical error rate is close to that obtained with perfect resource states and only teleportation errors.
This
demonstrates that selection based on incomplete detector records can substantially
improve the reliability of the computation in which the resources are consumed.

We further analyze how the improvement scales with code distance and how
it depends on the way the resource is consumed. For single-round
preparation, postselection substantially reduces the logical error rate,
but the reduction does not grow systematically with code distance over the
range studied. We attribute this to the ambiguity, within a single noisy
syndrome round, between long data-error strings and measurement faults,
which limits how much the visible record reveals about the logical value.
When each resource is instead prepared with $d$ rounds of syndrome
measurement, the gain further grows with code distance.

The remainder of this paper is organized as follows.
Section~\ref{sec:method} introduces the postselection framework
and neural-network models. Section~\ref{sec:mbqc} examines
resource preparation with $d$ syndrome rounds and its application to quantum memory. Section~\ref{sec:2d} presents the
results for single-round resource-state preparation and their transfer to
teleportation-based quantum memory. Section~\ref{sec:discussion} discusses the
implications and limitations of our results. Additional technical details
and numerical results are provided in the appendices.

\section{Online Postselector with Unresolved Boundaries}
\label{sec:method}

\subsection{Detector error models and temporal boundaries}
\label{sec:dem}

We briefly review detector error models to motivate our approach. A detector is a
parity of measurement outcomes that is deterministic in the absence of
noise, and each fault flips a specific set of detectors and possibly the
logical observable~\cite{Gidney_2021}. Representing detectors as nodes and faults as edges
gives the detector graph~\cite{10.1145/3505637,Higgott_2025}. Decoding infers the logical value from the
detector record $S$, the set of detectors that fire.

To read out a logical value, all data qubits are measured. Their outcomes
determine the logical observable and, combined with the last round of
stabilizer measurements, form a final layer of detectors on the top
temporal boundary of the detector graph~\cite{PhysRevA.86.032324} (Fig.~\ref{fig:overview}(a)).
A resource state, by contrast, must remain intact until it is consumed,
so its data qubits cannot be measured. Its detector graph therefore always
lacks this top layer (Fig.~\ref{fig:overview}(b)), which we refer to as an
open temporal boundary~\cite{mehta2026practicalcostmagicstate}. Faults near this boundary flip detectors that have
not yet been formed, so the visible record $S_{\mathrm{vis}}$ cannot
determine the logical value.

Consuming the resource closes the boundary. Teleportation or stitching
joins the detector graphs of different resource states and creates new
detectors across the stitched boundary (Fig.~\ref{fig:mbqc}(c)). These
detectors are part of the hidden record $S_{\mathrm{hid}}$: they become
available only after the resource has been consumed.

This distinction determines which detector outcomes can be used for postselection. A resource state whose internal detector outcomes indicate low decoding confidence can be discarded and prepared again. When the detector outcomes at the stitched boundary become available, the resource state has already been consumed. Rejecting it at this stage would require preparing the other chunks already stitched to it again, losing the benefit of preparing and selecting each resource independently. In general, the more detectors are visible at the time of postselection, the more errors can be filtered out, so resources prepared with $d$ rounds of syndrome measurement benefit more than single-round ones. Conversely, even perfect resource states cannot remove errors at the stitched boundary, which therefore limits the achievable logical error rate~\cite{staples2026scalablepostselectionquantumresources}.

\subsection{Partial free-energy difference}
\label{sec:information}

For a specified reference circuit, let $S$ denote its complete detector
record and $\hat\ell$ the prediction of a given reference decoder.
All probabilities below refer to this circuit and its noise model.
Borrowing language from statistical physics, the free-energy difference is defined as~\cite{Dennis_2002,Chubb_2021,PhysRevX.2.021004,4wvz-1p8m,mfyk-5j3x}
\begin{equation}
 \Delta F(S)
 = \log\frac{P(L=\hat\ell\mid S)}{P(L\neq\hat\ell\mid S)}.
 \label{eq:full-gap}
\end{equation}
Thus $e^{\Delta F(S)}$ is the ratio of the decoder's conditional success
and failure probabilities.

As discussed above, the full detector record can be decomposed as
$S=(S_{\mathrm{vis}},S_{\mathrm{hid}})$, where $S_{\mathrm{vis}}$ and
$S_{\mathrm{hid}}$ denote the information available at postselection and
the information unresolved until later measurements or operations that
consume the resource, respectively. For example, in a quantum memory,
syndrome measurements preceding the final data-qubit readout are visible,
whereas the terminal detectors that depend on that readout are hidden.
We average the decoder's success and failure
probabilities over the hidden record before taking their ratio, defining
the \emph{partial free-energy difference}
\begin{equation}
 \begin{aligned}
 \Delta F_P(S_{\mathrm{vis}})
 &\equiv \log\frac{P(\mathrm{success}\mid S_{\mathrm{vis}})}
                      {P(\mathrm{failure}\mid S_{\mathrm{vis}})} \\
 &= \log\frac{
  \displaystyle\sum_{S_{\mathrm{hid}}}
  P(L=\hat\ell\mid S)
  P(S_{\mathrm{hid}}\mid S_{\mathrm{vis}})
 }{
  \displaystyle\sum_{S_{\mathrm{hid}}}
  P(L\neq\hat\ell\mid S)
  P(S_{\mathrm{hid}}\mid S_{\mathrm{vis}})
 }.
 \end{aligned}
 \label{eq:partial-gap}
\end{equation}
Here the decoder acts on the complete record, while its reliability is
estimated from $S_{\mathrm{vis}}$ alone. The conditional failure probability
is $1/(1+e^{\Delta F_P})$, so selecting larger partial free-energy differences
preferentially accepts resources with lower decoding error.

Evaluating Eq.~\eqref{eq:partial-gap} requires marginalizing over hidden
detector records. Even when individual records are easy to decode,
exact marginalization or a largest-term approximation can be difficult
to evaluate. This motivates other approximate estimates of decoding reliability.

\subsection{Neural Network Training}
\label{sec:architecture}

We train a neural network to estimate the probability that a reference
decoder succeeds on the complete detector record, using only the visible
record as input. The expressive capacity of neural networks allows them
to learn complex relationships between detector patterns and decoding
reliability that may be difficult to capture with hand-designed heuristics~\cite{PhysRevLett.119.030501,Krastanov2017,Bausch2024}.
To construct the training data, circuit simulation~\cite{PhysRevA.70.052328,Gidney_2021} generates both the
complete detector record $S$ and the true logical outcome
$\ell_{\mathrm{true}}$. The reference decoder acts on $S$ to obtain a
prediction $\hat\ell$, yielding a binary $y$ that labels whether the decoder succeeds or not~\cite{carty2026graphneuralpostselectionquantum}.
\begin{equation}
 y=\mathbf{1}\{\hat\ell=\ell_{\mathrm{true}}\}.
 \label{eq:training-label}
\end{equation}

We emphasize the necessity of training to predict $y$ instead of $\ell_{\mathrm{true}}$, the latter being the standard practice of training neural decoders~\cite{Baireuther_2018,PhysRevA.99.052351,PhysRevResearch.2.033399,PhysRevResearch.7.013029} and postselecting from their confidence~\cite{dentelski2026neuralnetworkdecoderconfidence}. Direct supervision with $\ell_{\mathrm{true}}$ targets the probability
$P(L=\ell\mid S_{\mathrm{vis}})$ of a particular logical class, whereas
correctness supervision targets the decoding success probability
$P(y=1\mid S_{\mathrm{vis}})$. To illustrate this distinction, take
the reference decoder to be a maximum-likelihood decoder (MLD)~\cite{PhysRevA.90.032326}:
\begin{equation}
 \begin{aligned}
 &\max\nolimits_{\ell}P(L=\ell\mid S_{\mathrm{vis}}) \\
 &\quad=\max\nolimits_{\ell}\sum\nolimits_{S_{\mathrm{hid}}}
 P(S_{\mathrm{hid}}\mid S_{\mathrm{vis}})P(L=\ell\mid S) \\
 &\quad\leq\sum\nolimits_{S_{\mathrm{hid}}}
 P(S_{\mathrm{hid}}\mid S_{\mathrm{vis}})\max\nolimits_{\ell}P(L=\ell\mid S) \\
 &\quad=P(y=1\mid S_{\mathrm{vis}}).
 \end{aligned}
 \label{eq:max-marginalization}
\end{equation}
The first confidence measure selects a single logical class after
averaging over hidden records; the second allows the decoder to select
a class for each completed record before averaging its success
probability. These quantities generally differ because maximization
and marginalization do not commute.

In fact, if one fixes a canonical logical operator when generating the $\ell_{\mathrm{true}}$ label (as in the common packages such as Stim~\cite{Gidney_2021}), for larger codes $P(L=\ell\mid S_{\mathrm{vis}})$ approaches $50 \%$. This is because any detector events in $S_{\mathrm{hid}}$ supported on the canonical logical operator could flip its value, so without $S_{\mathrm{hid}}$ the estimate of $\ell_{\mathrm{true}}$ contains almost no information. On the other hand, estimating $y$ avoids this issue because $y$ is mostly insensitive to a single detector event in $S_{\mathrm{hid}}$.

We therefore use a two-stage pipeline to train the neural postselector (Fig.~\ref{fig:overview}(c)). In the first stage, a reference decoder acts on the complete detector record $S$ to predict $\ell_{\mathrm{true}}$, and its decoding correctness defines the label $y$ for each sample. The reference decoder can be a separately trained neural decoder or an off-the-shelf decoder~\cite{PhysRevLett.104.050504,Delfosse_2021,tobias2026optimaldecodingworm}. In the second stage, we train the neural postselector on $(S_{\mathrm{vis}},y)$, using only the detector record available before the resource is consumed.

Ideally, at a fixed physical noise rate $p$, minimizing standard binary
cross-entropy (BCE) on samples drawn from the physical noise distribution
yields the conditional success probability of the reference decoder
for the circuit used to generate the training labels.
The corresponding optimal network logit is
\begin{equation}
 \begin{aligned}
 f_\theta(S_{\mathrm{vis}};p)
 &=\log\frac{P(y=1\mid S_{\mathrm{vis}})}
                  {P(y=0\mid S_{\mathrm{vis}})} \\
 &=\Delta F_P(S_{\mathrm{vis}}).
 \end{aligned}
 \label{eq:training-target}
\end{equation}
We therefore train the network on the binary labels $y$ and use its output logit as the postselection score.

Classifying detector records arranged on a lattice is a task naturally
suited to convolutional neural networks (CNNs)~\cite{Ni_2020}. We therefore adopt a
residual CNN as the backbone of our neural postselector. Attention blocks
can further capture correlations between distant detector patterns~\cite{Bausch2024}.

For MBQC spacetime resources, we train on detector records sampled at
several noise rates. Since the
same detector record can be more or less reliable depending on the noise
rate, we pass $p$ to the network alongside $S_{\mathrm{vis}}$ using
feature-wise linear modulation (FiLM)~\cite{Perez2018}, so that the network evaluates each
record with the prior appropriate to its noise rate, as illustrated in
Fig.~\ref{fig:overview}(c). A comparison with a baseline CNN trained at a single noise rate without FiLM is presented in Appendix~\ref{app:training-comparison}.
For this mixed-noise training, we use weighted BCE with equal contributions
from each noise rate and balanced contributions from successful and failed
decodings within each rate. The sampling and sample weights are detailed
in Appendix~\ref{app:training-loss}.
Class balancing shifts the optimal logit by a noise-dependent constant
relative to $\Delta F_P$, preserving the ranking at fixed $p$.
The resulting score is used to rank a set of resource states for online postselection.

The network and labeling details differ slightly between the single-round
and $d$-round settings; see Appendix~\ref{app:setups}.

\section{Gains from $d$-Round Resource-State Preparation}
\label{sec:mbqc}
\label{sec:stitching}
\label{sec:mbqcresults}

\begin{figure*}[t]
\centering
\includegraphics[width=\textwidth]{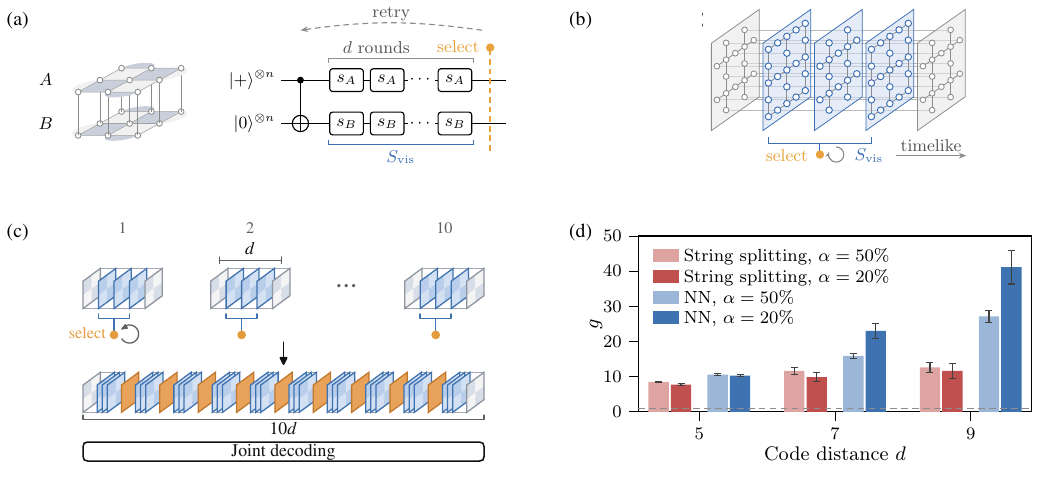}
\caption{Postselection of resource states prepared with $d$ rounds of
syndrome measurement.
(a)~A Bell pair prepared by a transversal CNOT between surface-code patches
$A$ and $B$, followed by $d$ rounds of noisy stabilizer measurements.
(b)~A foliated surface code, drawn as separated timelike slices of the
three-dimensional cluster state.
In (a) and (b), selection uses the visible record $S_{\mathrm{vis}}$; gray
layers are boundaries that remain unresolved at selection.
(c)~A $10d$-round quantum memory built by consuming ten such resources in
sequence. Each resource is selected before it is consumed, and the
assembled memory is decoded jointly after the final readout.
(d)~Logical-error suppression factor $g=\epsilon_0/\epsilon_\alpha$ of the
neural postselector and string splitting at
$p=q=p_{\mathrm{readout}}=0.5\%$, for per-resource acceptance rates
$\alpha=50\%$ (light) and $20\%$ (dark).}
\label{fig:mbqc}
\end{figure*}

We first consider resource states prepared with $d$ rounds of syndrome
measurement. Such a resource can be produced in two ways
(Fig.~\ref{fig:mbqc}(a,b)): by preparing a logical Bell pair and measuring
its stabilizers for $d$ rounds, or by preparing a $d\times d\times d$ block
of a three-dimensional cluster state and measuring it layer by layer, as in
MBQC. Both provide a visible preparation record while leaving boundary
information unresolved until consumption. Which route is preferable
depends on the hardware. With negligible
idling noise, the $d$ rounds can be paid for in time on the same qubits;
otherwise, the cluster-state route pays for them in space and avoids
idling. In either case, the visible record spans all $d$ rounds, allowing
postselection to suppress errors accumulated throughout the preparation.
We first evaluate the assembled memory; isolated $d$-round Bell pairs are
compared with single-round preparation in Fig.~\ref{fig:2d}(b).

We consider a $10d$-round quantum memory built by consuming ten such
resources in sequence, as shown in Fig.~\ref{fig:mbqc}(c).
Each resource is prepared independently and selected using its $d-1$ visible
interior detector layers, while its initial and final boundary layers
remain unresolved. Rejected resources are prepared again, and accepted
resources are held until they are consumed with additional idling noise neglected. The per-resource acceptance
rate $\alpha$ thus corresponds to $1/\alpha$ preparation attempts per
accepted resource on average. The nine boundaries between consecutive
resources and the initial and final boundaries of the assembled memory
remain unavailable to postselection. All detector layers are passed to a
joint MWPM decoder~\cite{10.1145/3505637,Higgott_2025} after the final readout.

We set the data, measurement, and final-readout noise probabilities to
$p=q=p_{\mathrm{readout}}$ and study $d=5,7,9$. The neural postselector is trained on the decoding outcomes of isolated resources with noisy final readout, using the complete record to generate labels and only the visible interior record as input (see Fig.~\ref{fig:appendix-readout-training} for a comparison with perfect-readout training).

Selection acts on an extended spacetime region in which errors can
accumulate. To assess the contribution of these bulk faults, we consider ideal resource states
with only teleportation errors: all interior data faults and all measurement faults are removed, while data faults at the nine boundaries between resources and the initial and final boundaries still occur with probability $p$. 
We use the same joint MWPM decoder as for noisy resources, without changing its edge weights.
The much lower memory error rate of this reference indicates that bulk faults are a dominant contribution to unpostselected logical failures in the regime studied. Sufficiently effective resource selection can strongly suppress memory errors and bring us close to the regime where only teleportation errors exist.

This behavior is observed with neural postselection at $\alpha=50\%$, as
shown in Fig.~\ref{fig:overview}(d). Selection substantially reduces the
memory logical-error probability across the noise rates studied. At
$p=0.005$, it approaches the teleportation-errors-only reference, despite
having no access to the boundary syndromes at the time of selection.
Thus, the reliability gain from selecting resources prepared with $d$ rounds survives
their subsequent use and brings the memory close to the performance
obtained with ideal resource states.

We use the FiLM-conditioned network of Sec.~\ref{sec:architecture},
trained across several noise rates (Appendix~\ref{app:training-comparison}).
We compare this neural postselector with the string-splitting method of
Staples \textit{et al.}~\cite{staples2026scalablepostselectionquantumresources}.
Starting from the most likely completion of the hidden syndrome, the string-splitting
algorithm finds a minimum-weight correction for each of the two logical
outcomes. Their difference contains a logical string, called the
\emph{critical string}. The algorithm projects this string onto the initial
and final boundaries and tests flipping one hidden syndrome bit at a time
at those locations. Each candidate is decoded again, and promising changes
are explored recursively up to a fixed depth. These boundary changes can
redistribute the critical string between the competing corrections, making
their weights more similar. The search thus identifies plausible hidden
syndromes that make the logical outcome ambiguous, providing an approximate
partial gap for ranking resources.

At the same per-chunk acceptance rate and $p=0.005$, neural postselection gives
larger logical-error suppression factors, as shown in
Fig.~\ref{fig:mbqc}(d). At $\alpha=50\%$, the neural gain increases from
approximately $11$ at $d=5$ to $27$ at $d=9$, compared with $9$ to $13$ for
string splitting. At $\alpha=20\%$, the neural gain reaches about $41$ at
$d=9$, compared with about $12$ for string splitting. The benefit of more
selective neural postselection becomes more pronounced at larger
distances. The memory gain therefore grows substantially over the
distances studied.

\section{Gains from Single-Round State Preparation}
\label{sec:2d}
\label{sec:2dresults}
\label{sec:mechanism}
\label{sec:teleportation}

The resources above come at a cost: $d$ rounds of syndrome measurement, paid for either in time or in space. When this spacetime budget is limited, a resource may be prepared with as little as a single round of syndrome measurement. We now ask how much postselection can still help in
this regime, and how the gain scales with code distance.

\begin{figure*}[t]
 \centering
 \includegraphics[width=\textwidth]{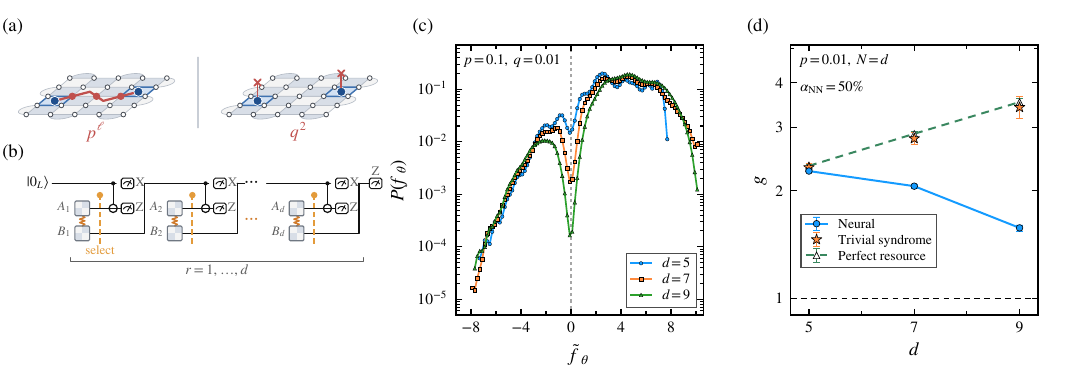}
 \caption{Single-round postselection in a teleportation-based memory and its limitations.
 (a)~A physical error chain of length $\ell$ and two measurement errors
 produce the same detection events, with leading-order probabilities
 $p^\ell$ and $q^2$, respectively.
 (b)~A quantum memory constructed from $N=d$ sequential teleportations
 using selected Bell pairs, followed by a final logical $Z$ measurement.
 (c)~Distributions of the signed logit $\tilde f_\theta$ at $p=0.1$ and
 $q=0.01$. The dip around zero deepens with increasing distance. 
 (d)~Memory gain versus code distance at $p=q=p_{\mathrm{idle}}=0.01$,
 comparing neural postselection, trivial-syndrome selection, and perfect
 Bell-pair preparation with the no-gain baseline $g=1$.
 Trivial-syndrome postselection approaches the perfect case, but its
 per-pair acceptance rate falls to $48.2\%$, $23.4\%$, and $9.0\%$ for
 $d=5,7,9$, respectively, imposing a rapidly increasing preparation cost.
 Neural postselection at fixed acceptance rate $\alpha=50\%$ instead gives a
 decreasing gain.}
 \label{fig:mechanism}
 \label{fig:teleportation}
\end{figure*}

Specifically, we consider logical Bell pairs prepared in a single round for use
in a teleportation-based quantum memory, as illustrated in
Fig.~\ref{fig:teleportation}(b). Depolarizing errors of probability $p$ act on patch
$B$ of each shared physical Bell pair, followed by one round of $X$- and
$Z$-type stabilizer measurements with outcome-flip probability $q$~\cite{Dennis_2002,Wang_2003}.
The individual outcomes $s_A$ and $s_B$ are random even without faults,
but their joint parities are fixed. These parities reveal preparation
faults and provide the sole input to the postselector. We assess both
the Bell pairs themselves and the memory built by consuming them.

For an isolated Bell pair, we decode the noisy preparation syndromes
together with perfect final measurements. The fidelity is $1-\epsilon_0$,
where $\epsilon_0$ is the reference decoder's failure probability.
The postselector must predict this fidelity before the final measurements,
using only the preparation syndromes.

We first assess the memory built from $N=d$ sequential teleportations. Each resource is postselected using a single noisy syndrome round, while the memory decoder uses the combined record from all $d$ teleportations.
At fixed per-pair acceptance rate $\alpha=50\%$, the memory gain decreases
with distance over the range studied, as shown in Fig.~\ref{fig:mechanism}(b,d).
Trivial-syndrome selection approaches the perfect-Bell reference, but its
acceptance falls rapidly with distance. The postselector is trained to predict whether
an isolated Bell pair will decode correctly with perfect final measurements,
whereas the memory also includes subsequent noisy operations. This
difference between the training target and the resource's eventual use
may limit the transfer of the isolated-resource gain to the memory.

We express decoding confidence using the signed logit
\begin{equation}
 \tilde f_\theta=(2y-1)\left|f_\theta(S_{\mathrm{vis}})\right|,
 \label{eq:signed-score}
\end{equation}
where $y$ is the correctness label in Eq.~\eqref{eq:training-label}.

A possible limitation on single-round postselection is the ambiguity
between a long physical error chain and two measurement errors.
A physical error chain produces detection events at its two endpoints~\cite{Dennis_2002}.
The same events can arise if just these two measurements are wrong, as
illustrated in Fig.~\ref{fig:mechanism}(a). A single noisy syndrome round
does not distinguish the two explanations. Neglecting path multiplicities,
their probabilities scale as $p^\ell$ and $q^2$, respectively, so the
measurement-error explanation is favored when
\begin{equation}
 p^\ell \lesssim q^2,
 \qquad
 \ell_c \simeq \frac{2\log(1/q)}{\log(1/p)}.
 \label{eq:chainlength}
\end{equation}
Thus, as the chain becomes longer, the decoder can attribute its endpoints
to measurement faults and miss the physical errors connecting them. 
Since this argument relies on an error-chain structure, it does not apply to more general codes, particularly those with linear confinement. 

For postselection, the difficulty is that an unreliable resource can then
appear reliable. When long error chains are mistaken for measurement faults, configurations with a nearly vanishing gap under perfect syndrome measurements can acquire an apparent gap that grows with distance.
Near threshold, the typical logical gap has a small slope with distance, so this shift can make
unreliable resources appear comparable to typical ones (see
Appendix~\ref{app:run-truncation} for details). Interestingly, this argument
does not rule out an exponential postselection gain when $p_c=1/2$, as
in the repetition code, for which we give an independent proof in
Appendix~\ref{app:repetition}.
To show more clearly how the dip around zero develops with increasing code distance, Fig.~3(c) presents the signed-logit distributions at $p=0.1$ and $q=0.01$. The distribution changes from relatively smooth at small distances to increasingly depleted near zero at larger distances.

\begin{figure*}[t]
\centering
\includegraphics{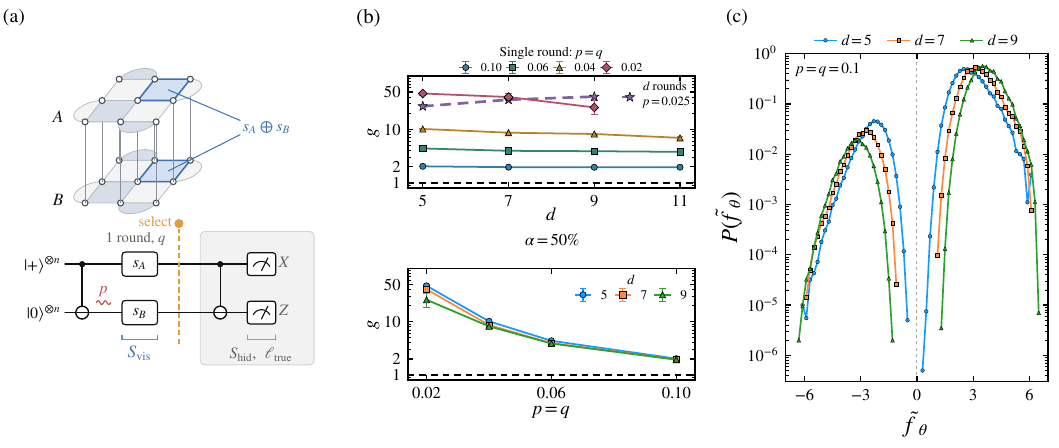}
\caption{Postselection of isolated Bell resources with one or $d$ preparation rounds.
(a)~Single-round preparation and selection; the shaded perfect-readout circuit
supplies training labels and is hidden from the selector.
(b)~Gain $g=\epsilon_0/\epsilon_\alpha$ at $\alpha=50\%$.
Upper: single-round results (solid curves) compared with $d$-round Bell
preparation (purple dashed curve) at
$p_{\mathrm{Bell}}=q=p_{\mathrm{data}}=0.025$.
Lower: single-round gain versus $p=q$.
Single-round postselectors trained at $p=q=0.1$ are applied at lower noise
without retraining. Black dashed lines mark $g=1$.
(c)~Single-round signed-logit distributions at $p=q=0.1$, with sign determined
by decoding correctness.
The selector receives only the noisy preparation record in both settings.
The single-round results use a full-record neural reference decoder, whereas the $d$-round results use
MWPM with a perfect final Bell measurement (Appendix~\ref{app:setups}). 
}
\label{fig:2d}
\end{figure*}

We next quantify the postselection gain for isolated Bell pairs, whose
preparation circuit is shown in Fig.~\ref{fig:2d}(a).
For the single-round results in Fig.~\ref{fig:2d}(b) and (c), we train a postselector at each distance at
$p=q=0.1$ and apply it at lower noise rates.

Accepting half of the Bell pairs ($\alpha=50\%$) gives a suppression factor
$g=\epsilon_0/\epsilon_\alpha$ that is approximately independent of code
distance, as shown in Fig.~\ref{fig:2d}(b). The gain nevertheless
increases substantially as
$p=q$ decreases, with curves for different distances nearly overlapping.
Thus, selection becomes more effective at lower noise, without a growing
advantage as distance increases over the range studied.

The widening dip around $\tilde f_\theta=0$ in Fig.~\ref{fig:2d}(c)
suggests that the familiar picture of failures concentrated near zero
confidence~\cite{mfyk-5j3x} may not hold for online single-round postselection.

For comparison, Fig.~\ref{fig:2d}(b) also shows the gain for isolated Bell
pairs prepared with $d$ syndrome rounds using the circuit in
Fig.~\ref{fig:mbqc}(a). At $p_{\mathrm{Bell}}=q=p_{\mathrm{data}}=0.025$
and $\alpha=50\%$, the gain increases from approximately $27$ to $36$ and
$41$ for $d=5,7,9$, respectively, contrasting with the approximately
constant single-round gain over the same distance range. The two settings
use different noise rates and reference decoders for practical reasons, as detailed in
Appendix~\ref{app:setups}.

\section{Discussion and Outlook}
\label{sec:discussion}

We have studied neural postselection of quantum resources when the detector
record is incomplete at the time of selection. Training on decoding outcomes
from complete records allows the network to rank resources using only the
information available before they are consumed, without explicitly enumerating
hidden boundary configurations during selection. For spacetime
resources, the observed gain increases with distance and exceeds that of the
tested string-splitting heuristics at equal acceptance. For single-round Bell-state
preparation, postselection substantially reduces logical errors, although the
gain does not grow systematically with code distance over the range studied
and transfers only partially to teleportation-based memory. These results
suggest that both the available syndrome history and the subsequent use of a
resource matter for effective online postselection.

The training framework may also be extended to other code families, including
quantum low-density parity-check codes~\cite{PhysRevResearch.2.043423,Lee2026}. Although the convolutional
architectures used here exploit the surface-code lattice, predicting decoding
success from a partial record does not require this geometry. One possible
extension is to use graph neural networks on Tanner graphs or suitable
detector–fault graphs to represent the relevant code and circuit structure~\cite{PhysRevResearch.7.023181,Maan2025,carty2026graphneuralpostselectionquantum}.
For codes encoding multiple logical qubits, the postselector could use a
single prediction of overall decoding success or learn separate reliability
estimates for individual logical observables, following the idea of marginal
decoding. The latter would provide more detailed information without
explicitly classifying every joint logical sector~\cite{Lee2026}, although correlations
between logical failures would need to be considered when assessing the
resource as a whole. Exploring these architectures and training targets would
help assess the applicability of neural postselection beyond surface codes.

Greater GPU resources would allow training and evaluation at larger code
distances, helping to establish whether the observed distance dependence
persists beyond the present numerical range. Once trained, the postselector
requires a neural-network forward pass and is amenable to GPU acceleration
and batched inference, offering the potential to process many resource
candidates efficiently in parallel. However, it is difficult to directly compare the speed of our GPU implementation with that of CPU-based methods. 

Finally, the limited transfer of single-round Bell-state improvements to
teleportation-based memory detailed further in Appendix~\ref{app:chunk-transfer} motivates training objectives that more closely
reflect how a resource will be used. Training circuits could include
representative consumption or stitching operations so that the labels
capture their contribution to the final decoding outcome while the
postselector still receives only the record available at selection time.
This may help identify resources whose improved reliability survives their
incorporation into a larger computation. Evaluating such schemes together
with their acceptance rates and preparation costs would clarify their
practical benefit.

\begin{acknowledgments}
Hongkun Chen thanks David A. Huse for helpful discussions.
AI-assisted tools were used to support code development and language editing. H.C. acknowledges support from NSF QuSEC-TAQS OSI 2326767. This research was supported in part by NSF QLCI grant OMA-2120757, including an Institute for Robust Quantum Simulation (RQS) seed grant.
\end{acknowledgments}

\section*{Data and code availability}
The evaluation data, pretrained models, and code for simulation, training, evaluation, and plotting are publicly available at \url{https://github.com/hkchen2001/neural-postselection}.

\appendix

\section{Mixed-noise training and sample weighting}
\label{app:training}
\label{app:training-loss}

Training a single postselector across several physical noise rates requires
specifying how the data at each rate contributes to the shared model.
For the noise-conditioned postselector, we give equal weight to each
training rate $p\in\mathcal P$ and balance successful and failed reference
decodings separately within each rate. The resulting objective is
\begin{equation}
 \mathcal L=\frac{1}{|\mathcal P|}\sum_{p\in\mathcal P}\mathcal L_p,
 \label{eq:mixed-noise-loss}
\end{equation}
where $\mathcal L_p$ is the class-balanced binary cross-entropy at rate $p$.
We implement the average over rates by drawing the same number of samples
from each rate in every batch, so their relative weighting does not depend
on the sizes of the collected datasets.

At a fixed rate, let $N_1(p)$ and $N_0(p)$ denote the numbers of recorded training samples for successful and failed decoding, respectively, and
write $N(p)=N_1(p)+N_0(p)$. Assigning each sample with label
$y\in\{0,1\}$ the weight
\begin{equation}
 w_y(p)=\frac{N(p)}{2N_y(p)}
 \label{eq:class-weights}
\end{equation}
gives
\begin{equation}
 \begin{aligned}
 \mathcal L_p
 &=\frac{1}{N(p)}\sum_{i=1}^{N(p)}
 w_{y_i}(p)\,\ell_{\mathrm{BCE}}\!\left(f_\theta(S_i;p),y_i\right)\\
 &=\frac12\left[
 \frac{1}{N_1(p)}\sum_{i:y_i=1}\ell_i
 +\frac{1}{N_0(p)}\sum_{i:y_i=0}\ell_i\right],
 \end{aligned}
 \label{eq:weighted-loss-rate}
\end{equation}
where $S_i$ is the visible detector record and $\ell_i$ is its binary
cross-entropy loss. The two classes, therefore, contribute equally at each
rate, even though their physical probabilities vary with $p$.

Samples are kept according to their correctness labels, preserving
the detector-record distribution within each class. We collected $\approx 10^7$ successful samples and $\approx 10^6$ failed samples per rate, for which
\begin{equation}
 w_1=\frac{11}{20}=0.55,\qquad w_0=\frac{11}{2}=5.5.
 \label{eq:fixed-quota-weights}
\end{equation}
In practice, the weights are computed from the actual counts, which can differ slightly from the targeted number. 
Class balancing also changes the interpretation of the learned score.
In the population limit, the balanced loss assigns equal prior weight
to successful and failed decoding, so the network logit at the ideal
optimum satisfies
\begin{equation}
 \begin{aligned}
 f_\theta(S_{\mathrm{vis}};p)
 &=\log\frac{P(S_{\mathrm{vis}}\mid y=1,p)}
                  {P(S_{\mathrm{vis}}\mid y=0,p)}\\
 &=\Delta F_P(S_{\mathrm{vis}};p)
   -\log\frac{P(y=1\mid p)}{P(y=0\mid p)},
 \end{aligned}
 \label{eq:balanced-logit}
\end{equation}
where the probabilities refer to the physical noise distribution, and the second equality follows from Bayes' rule. At fixed $p$, the prior term is independent of the detector record, so the optimal balanced score preserves the ranking by $\Delta F_P$. Recovering physical success probabilities would require adding this term to the logit before applying the sigmoid, whereas our postselection procedure only uses the score to rank resources at each noise rate.

\subsection{Network and labeling details}
\label{app:setups}

For single-round preparation of surface-code Bell states, we use a
two-dimensional residual CNN trained with standard BCE. Training labels are
generated by a separately trained offline neural decoder that has access to
the final readout. We do not use attention or noise-rate conditioning in
this setting.

For MBQC spacetime resources, whose visible record spans $d$ rounds, we use
a three-dimensional residual CNN augmented with attention blocks and FiLM
conditioning, trained with the weighted loss described above. Training
labels are generated by minimum-weight perfect matching (MWPM) decoding of
the complete record of an isolated block. Attention blocks allow the network to combine information across distant detector locations, while FiLM conditions its predictions on the physical noise rate. Appendix~\ref{app:training-comparison} compares the mixed-noise FiLM model with a CNN that also includes attention but is trained at a single noise rate without FiLM.

For the isolated $d$-round Bell pairs in Fig.~\ref{fig:2d}(b), we use a
three-dimensional residual CNN trained with standard BCE at
$p_{\mathrm{Bell}}=q=p_{\mathrm{data}}=0.025$. Data depolarization acts on
patch $B$ after Bell-pair creation and on both patches between syndrome
rounds. Labels indicate full-record MWPM success; the input contains only
the noisy preparation record, excluding the final perfect Bell measurement.
Evaluation uses $2\times10^6$ held-out samples per distance. The $d=5,7$ models are evaluated after ten training epochs and the $d=9$ model after four epochs.

\section{Comparison with the single-noise-rate CNN baseline}
\label{app:training-comparison}

To assess whether mixed-noise training with FiLM improves resource
selection at low noise, we compare it with a CNN trained at
$p=q=p_{\mathrm{readout}}=0.025$ and applied at lower rates without
retraining. This baseline is a residual 3D CNN with attention, but has
neither FiLM layers nor an explicit noise-rate input. The FiLM model
is initialized from the baseline and fine-tuned for three epochs at
$p\in\{0.005,0.01,0.015,0.02,0.025\}$ with the sampling and weights
described in Appendix~\ref{app:training-loss}. An embedding of
$\log[p/(1-p)]$ modulates the convolutional and attention features
through learned affine transformations~\cite{Perez2018} and also conditions the output
score. Fine-tuning updates both the original network and the added
parameters.

\begin{figure*}[t]
 \centering
 \includegraphics[width=\textwidth]{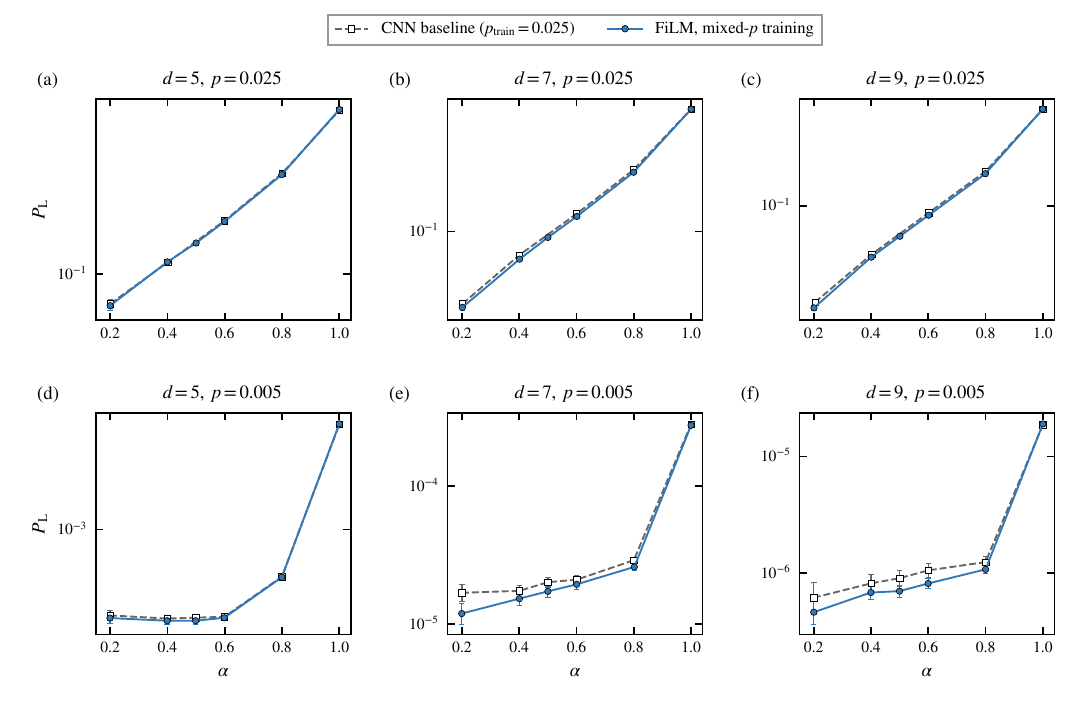}
 \caption{Effect of mixed-noise FiLM training on resource postselection.
 The baseline CNN is trained at $p=0.025$ and evaluated without
 retraining; both networks include attention and use noisy-readout
 training labels. Columns show $d=5,7,9$, while the upper and lower
 rows use $p=q=p_{\mathrm{readout}}=0.025$ and $0.005$, respectively.
 The logical-error probability of the complete ten-chunk memory is
 plotted against measured per-chunk acceptance $\alpha$; lines guide
 the eye. Error bars are pointwise 95\% Clopper--Pearson intervals.
 In the lower row, both methods randomize threshold ties. The baseline
 pools three completed runs in panel (d), six in panel (e), and seven
 of twenty planned fixed-budget runs in panel (f).}
 \label{fig:appendix-conditioning}
\end{figure*}

Both postselectors receive the same visible interior detector record
and are supervised by decoding isolated $d$-round chunks with noisy
final readout. We evaluate the selected resources in the complete
$10d$-round memory of Sec.~\ref{sec:mbqc}, using the same noise model
and joint MWPM decoding for both methods. The logical-error probability
in Fig.~\ref{fig:appendix-conditioning} therefore measures how well
selection improves the assembled memory.

At $p=0.005$, both methods randomly accept a fraction of the samples whose scores equal the threshold to obtain the desired acceptance rate.

At $p=0.025$, the two postselectors yield nearly the same memory error
at comparable acceptance for all three distances, as one would expect
since both networks were trained at this noise rate. At $p=0.005$,
the single-noise baseline is applied outside its training distribution,
and the comparison depends on code distance. For $d=5$, both methods
reach a memory error of about $3.5\times10^{-4}$ near $50\%$
acceptance, with little further change as the FiLM acceptance is
reduced to $20\%$. This plateau is consistent with selection favoring
chunks with no visible detection events. Once only such chunks remain,
they all receive the same score, so reducing acceptance amounts to
randomly choosing among them. At $d=7$ and $9$, the FiLM memory error
continues to fall as acceptance is reduced, and the separation between
the two methods is more apparent. At $d=9$, the FiLM model reduces the memory error rate relative to the baseline CNN by approximately $23\%$ at $50\%$ acceptance and $25\%$ at $20\%$ acceptance.

Training at several noise rates exposes the model to detector patterns
and decoding outcomes relevant to low-noise operation, while FiLM
allows the same visible record to receive a noise-dependent score.
Together these changes provide a way to refine the ranking of already
reliable resources, for which small differences in decoding success
probability can matter for postselection. 
This comparison shows the benefit of training at multiple noise rates with FiLM over using a CNN trained at a single noise rate.

\section{Chain ambiguity and the typical gap}
\label{app:run-truncation}

We argue that postselection based on a single noisy syndrome
round can lose its advantage near threshold. The intuition is that a long
data-error chain looks the same as two measurement errors at its ends, so the
postselector misses such chains. Near threshold, these misses can make
low-quality resources look as confident as high-quality ones.

We aim to identify resources that can be reliably decoded using the perfect syndrome, although the postselector has access only to a single noisy syndrome round.
We use independent bit-flip errors of probability $p$ and a single syndrome
round with independent measurement flips of probability $q$, where
$0<p,q<1/2$. Here $q$ is the flip probability of the visible parity itself.
Logarithms are natural, and the large-distance limit is taken at fixed
$p$ and $q$.

An isolated data-error chain of length $\ell$ produces the same two
syndrome endpoints as two measurement errors at those endpoints. These two
fault configurations therefore cannot be distinguished from the single-round
record alone. Holding all other faults fixed, their probability ratio is
\begin{equation}
 \begin{aligned}
 \frac{W_{\mathrm{chain}}}{W_{\mathrm{meas}}}
 &=\left(\frac{p}{1-p}\right)^\ell
  \left(\frac{1-q}{q}\right)^2\\
 &=e^{-\ell w_p+2w_q},
 \end{aligned}
\end{equation}
where $w_x=\log[(1-x)/x]$. The measurement-error explanation is more
likely when $\ell>\ell_c$, where
\begin{equation}
 \ell_c(p,q)=\frac{2w_q}{w_p}.
 \label{eq:rep-cutoff}
\end{equation}
This local crossover length sets the scale beyond which a data-error chain
can be mistaken for two measurement faults.

To estimate the cumulative effect, consider a fixed logical path of length
$L=\lambda d$, with $\lambda$ a geometric factor. If $N$ of its edges carry
errors, the gap between complementary path configurations is
$\Delta_{\mathrm{path}}=w_p(L-2N)$. A nearly zero gap requires $N\simeq L/2$.
For a tractable estimate, rather than fixing $N$, we approximate the error indicators along the path
by independent Bernoulli variables with a probability of $1/2$. We also approximate the crossover scale (Eq.~\ref{eq:rep-cutoff}) as a hard cutoff, i.e., all data-error chains longer than
$K=\lfloor\ell_c\rfloor$ are mistaken for measurement faults and omitted from the inferred configuration.

Let $I_{i,k}$ indicate that a sequence of $k$ consecutive errors along the logical path, bounded
on both sides by error-free edges, starts at position $i$. At a fixed
interior starting position, this specifies $k+2$ independent binary
outcomes, so $\mathbb E I_{i,k}=2^{-k-2}$. 
Writing $R$ for the number of omitted data errors, we obtain
\begin{equation}
 \begin{aligned}
 \mathbb E R&=\sum_{k>K}k\sum_i\mathbb E I_{i,k}+O(1)\\
 &=L\sum_{k=K+1}^{\infty}k\,2^{-k-2}+O(1)
 =L\frac{K+2}{2^{K+2}}+O(1).
 \end{aligned}
\end{equation}
The sum over $i$ runs over valid interior starting points; boundary corrections
to the expectation are $O(1)$ at fixed $K$.
Each omitted error increases the path gap by $2w_p$, giving
\begin{equation}
 \begin{aligned}
 \mathbb E\,\delta\Delta_{\mathrm{path}}&=a(p,q)d+O(w_p),\\
 a(p,q)&=\lambda w_p\frac{K+2}{2^{K+1}}.
 \end{aligned}
 \label{eq:truncation-coefficient}
\end{equation}

Let $\Delta F$ be the log ratio of the two logical-sector probabilities
conditioned on a perfect syndrome. For the near-threshold comparison,
assume that its typical magnitude obeys
\begin{equation}
 |\Delta F|_{\mathrm{typ}}=b(p)d+o(d),
 \label{eq:typical-gap-slope}
\end{equation}
with $b(p)\to0$ as $p\to p_c^-$. 

The proposed mechanism compares the shift $a(p,q)$ with this typical slope.
If near-zero-gap configurations acquire an apparent gap comparable
to that of typical resources, selecting based on confidence may lose its
exponential advantage. The path estimate provides a scale for this effect;
its relation to the actual posterior ranking must still be established.

For $0<p_c<1/2$ and any fixed $0<q<1/2$, the cutoff remains finite as
$p\to p_c^-$. The estimate $a(p,q)$ therefore stays bounded away from zero
while $b(p)\to0$. Thus $a(p,q)/b(p)\to\infty$, and in particular
$a(p,q)>b(p)$ for $p$ sufficiently close to $p_c$ from below.

\section{Exponential gain in the repetition code}
\label{app:repetition}

In contrast to the heuristic argument of Appendix~\ref{app:run-truncation} for
codes with $0<p_c<1/2$, we show that for the repetition code, postselecting on a
single noisy syndrome round with a fixed acceptance fraction yields an
exponential gain in the distance at every $p<p_c$. The intuition is that a large
syndrome count signals that close to half of the bits are flipped, which is
exactly when majority decoding fails. Postselecting on a small syndrome count
therefore rejects most failures. This feature is specific to the repetition code and does not
carry over to codes such as the surface code, where a failure can be caused by
errors along a single path of length about $d$, which barely changes the total
syndrome count.

For fixed $0<p,q<1/2$ and odd distance $d$, let
$E_i\sim\operatorname{Bernoulli}(p)$ be independent
data errors. Perfect-syndrome majority decoding of the 1d repetition code fails on the error set
$F_d=\{N_E>d/2\}$, where $N_E=\sum_iE_i$, with a threshold of $p_c=1/2$. The postselector
observes the $d-1$ noisy adjacent-pair checks
\begin{equation}
 Y_i=E_i\oplus E_{i+1}\oplus M_i,\qquad i=1,\ldots,d-1,
\end{equation}
where the $M_i\sim\operatorname{Bernoulli}(q)$ are independent of each
other and of the data errors. It accepts the fraction $\alpha$ with the
smallest values of $\sum_iY_i$~\cite{nh49-52y2}. Define
\[
 k_d=\min\{k:\mathcal P(\textstyle\sum_iY_i\le k)\ge\alpha\}.
\]
Accept counts below $k_d$, reject those above it, and randomize at $k_d$
to obtain acceptance exactly $\alpha\in(0,1)$, fixed as $d$ increases.
Measurement noise affects only the available record, not $F_d$.
Writing $\epsilon_{0,d}=\mathcal P(F_d)$ and
$\epsilon_{\alpha,d}=\mathcal P(F_d\mid\mathrm{accept})$, the gain is
\begin{equation}
 g_d=\frac{\epsilon_{0,d}}{\epsilon_{\alpha,d}}
 =\frac{\alpha}{\beta_d},\qquad
 \beta_d=\mathcal P(\mathrm{accept}\mid F_d).
 \label{eq:rep-gain}
\end{equation}

A clean check is nonzero with probability $r=2p(1-p)$. Measurement flips give
\begin{equation}
 \begin{aligned}
 \mu:=\mathcal P(Y_i=1)&=(1-q)r+q(1-r)\\
 &=q+(1-2q)\,2p(1-p)<\frac12.
 \end{aligned}
 \label{eq:rep-density}
\end{equation}
Checks more than one position apart are independent, so
$\sum_iY_i/(d-1)\to\mu$ in probability and the fixed-acceptance cutoff satisfies
$k_d/(d-1)\to\mu$. Majority failures, however, are dominated by patterns
with just over half the bits wrong, whose noisy syndrome density tends to
$1/2$. This density separation allows counting to reject failures.

To bound their accepted fraction, introduce a reference distribution
$\mathcal R$ with fair independent data bits and unchanged measurement
noise, keeping the same cutoff $k_d$. Each clean syndrome has exactly two
complementary data strings as preimages and is therefore equally likely
under $\mathcal R$. Independent measurement flips preserve this uniformity,
so $\sum_iY_i\sim\operatorname{Bin}(d-1,1/2)$ under $\mathcal R$.
The measurement factors cancel in the likelihood ratio:
\begin{equation}
 \frac{\mathcal P(E)}{\mathcal R(E)}
 =\rho^d e^{-w_p(N_E-d/2)}\le\rho^d\quad\text{on }F_d,
\end{equation}
where $\rho=2\sqrt{p(1-p)}$. The first failing binomial term gives
\begin{equation}
 \begin{aligned}
 \epsilon_{0,d}&\ge
 \binom{d}{(d+1)/2}p^{(d+1)/2}(1-p)^{(d-1)/2}\\
 &\ge c_p\frac{\rho^d}{\sqrt d}
 \end{aligned}
\end{equation}
for some $c_p>0$ at sufficiently large odd $d$; the $1/\sqrt d$ factor
comes from the central binomial coefficient. Every accepted sample satisfies
$\sum_iY_i\le k_d$. Applying the likelihood-ratio bound on $F_d$ and then
the lower bound on $\epsilon_{0,d}$ gives
\begin{equation}
 \begin{aligned}
 \beta_d
 &=\frac{\mathcal P(\mathrm{accept}\cap F_d)}{\epsilon_{0,d}}\\
 &\le\frac{\rho^d\,\mathcal R(\mathrm{accept}\cap F_d)}{\epsilon_{0,d}}\\
 &\le\frac{\rho^d\,\mathcal R(\sum_iY_i\le k_d)}{c_p\rho^d/\sqrt d}\\
 &=c_p^{-1}\sqrt d\,\mathcal R(\sum_iY_i\le k_d)\\
 &\le c_p^{-1}\sqrt d\,
 \exp\!\left[-(d-1)D_{\mathrm B}
 \!\left(\frac{k_d}{d-1}\middle\Vert\frac12\right)\right],
 \end{aligned}
\end{equation}
where the last line uses the binomial lower-tail bound~\cite{Touchette2009}. The Bernoulli
relative entropy is $D_{\mathrm B}(x\Vert1/2)=x\log(2x)+(1-x)\log[2(1-x)]$.
Since $\sqrt d$ does not affect the exponential rate, $g_d=\alpha/\beta_d$
gives
\begin{equation}
 \liminf_{\substack{d\to\infty\\d\ {\rm odd}}}\frac{\log g_d}{d}
 \ge D_{\mathrm B}(\mu\Vert1/2)>0.
 \label{eq:rep-exponent}
\end{equation}
Thus counting gives exponential gain for every fixed $0<p,q<1/2$ and
$0<\alpha<1$; an optimal postselector can do at least as well.

Near threshold, writing $\delta=1/2-p$ gives
$D_{\mathrm B}(\mu\Vert1/2)=8(1-2q)^2\delta^4+O(\delta^8)$, which sets a lower bound for the gain.

\section{Supplementary $d$-round postselection results}
\label{app:mbqc-supplement}

\subsection{Acceptance and distance dependence}

\begin{figure*}[t]
\centering
\includegraphics[width=\textwidth]{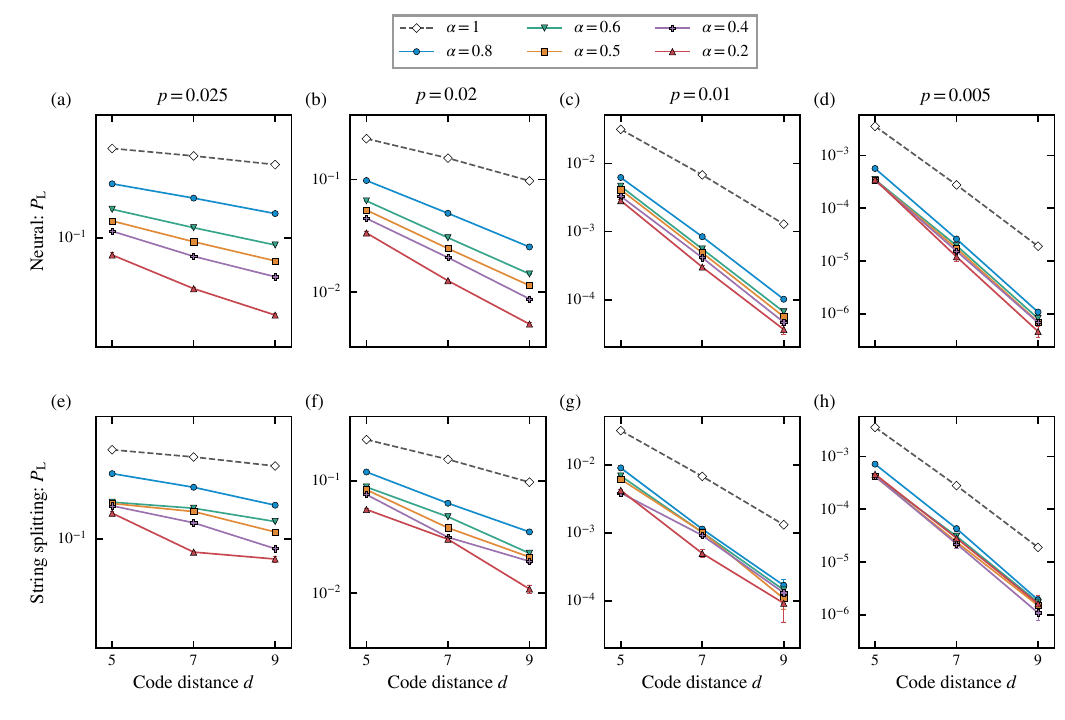}
\caption{Acceptance and distance dependence of MBQC memory errors. The upper row shows the noisy-readout-trained mixed-noise FiLM postselector, and the lower row shows string splitting. Columns correspond to the four physical noise rates, with the same vertical limits for both methods at each rate. Colors and markers distinguish per-chunk acceptance rates. Each point is the measured failure probability of a complete $10d$-round memory. The baseline without postselection ($\alpha=1$) is marked with a dashed line. All sampled points are shown, and connecting lines guide the eye.}
\label{fig:appendix-mbqc-scan}
\end{figure*}

To examine how the memory improvement depends on acceptance and code distance, Fig.~\ref{fig:appendix-mbqc-scan} extends the comparisons in Sec.~\ref{sec:mbqc} to $d=5,7,9$, $p=q=p_{\mathrm{readout}}\in\{0.005,0.01,0.02,0.025\}$, and per-chunk acceptance rates $\alpha\in\{1,0.8,0.6,0.5,0.4,0.2\}$. Here, $\alpha=1$ denotes no postselection. We use the same noisy-readout-trained mixed-noise FiLM postselector and string-splitting implementation as in the main text. Each error probability refers to a complete $10d$-round memory assembled from ten accepted chunks and decoded jointly by MWPM.

The neural postselector gives lower memory errors than string splitting, although the size of the improvement varies with noise rate and code distance. At $50\%$ acceptance and $p=0.01$, the memory error is approximately $33\%$, $52\%$, and $48\%$ lower for $d=5,7,9$, respectively. At $p=0.005$, the corresponding reductions are approximately $20\%$, $28\%$, and $54\%$.

\subsection{Transfer from isolated chunks to the assembled memory}\label{app:chunk-transfer}

We compare the improvement from postselection on isolated chunks with that in a memory assembled from ten accepted chunks. For each code distance, we use a CNN with attention trained at $p=0.025$ on isolated $d$-round chunks with perfect final readout, and evaluate the same trained model on both tasks. In both cases, the postselector observes only the $d-1$ interior detector layers of each chunk. These models differ from the mixed-noise FiLM models used in Sec.~\ref{sec:mbqc}.

We use perfect final readout for the isolated chunks to make the number of noisy boundary layers per chunk closer to that in the assembled memory. The ten-chunk memory has eleven such layers: nine at the boundaries between chunks and two at its initial and final boundaries. An isolated chunk with perfect final readout has one boundary data-error layer, at its initial boundary, whereas noisy final readout would add a second. The perfect-readout convention therefore gives a closer comparison in this counting.

To compare errors over different durations, we convert the full-memory error probability into an effective error per chunk. If each chunk independently flips the logical bit with probability $\epsilon$, the error probability after ten chunks is $P=[1-(1-2\epsilon)^{10}]/2$~\cite{Acharya2025}. We therefore define
\begin{equation}
\epsilon_{\mathrm{eff}}(P)=\frac{1-(1-2P)^{1/10}}{2},\qquad 0\leq P<\frac12.
\label{eq:appendix-effective-chunk}
\end{equation}
This conversion provides a common basis for comparison; it does not assume that errors in the jointly decoded memory actually occur as independent logical flips. We compare the improvements relative to each task's unselected baseline:
\begin{equation}
\begin{aligned}
g_{\mathrm{iso}}(\alpha)&=\frac{\epsilon_{\mathrm{iso}}(1)}{\epsilon_{\mathrm{iso}}(\alpha)},\\
g_{\mathrm{eff}}(\alpha)&=\frac{\epsilon_{\mathrm{eff}}[P_{\mathrm L}(1)]}{\epsilon_{\mathrm{eff}}[P_{\mathrm L}(\alpha)]},
\end{aligned}
\label{eq:appendix-transfer-gains}
\end{equation}
where $\epsilon_{\mathrm{iso}}(\alpha)$ is the isolated-chunk decoding error probability.

\begin{figure*}[t]
\centering
\includegraphics[width=\textwidth]{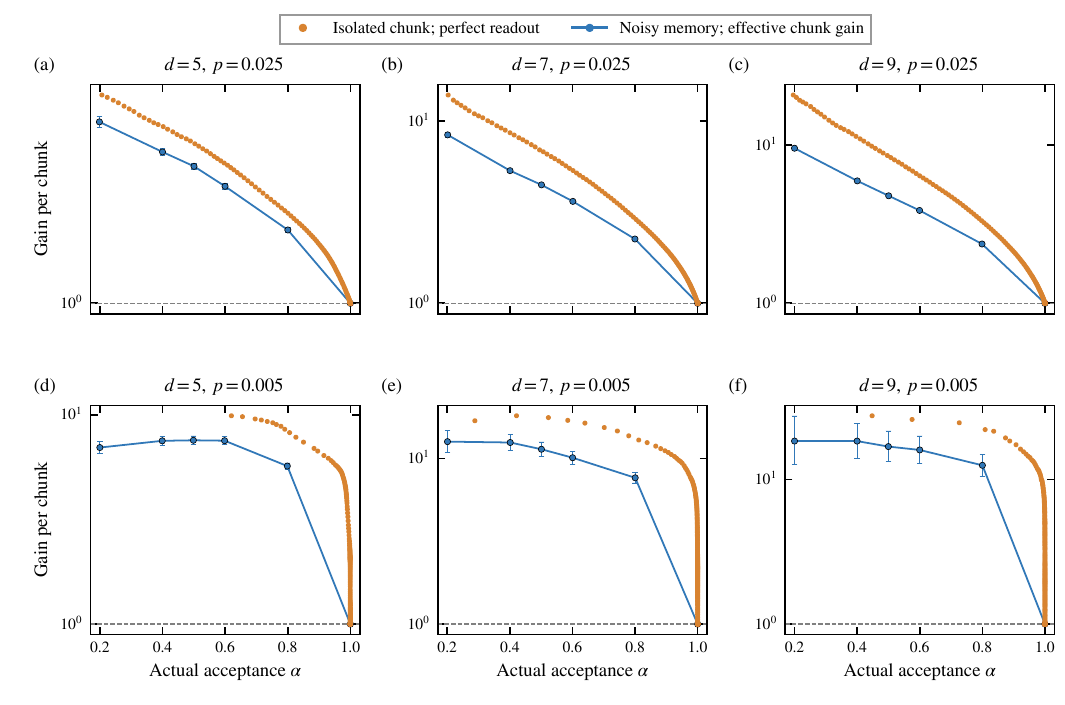}
\caption{Postselection improvement for isolated chunks and the assembled ten-chunk memory, using the same trained CNN for both tasks at each code distance. Columns show $d=5,7,9$, and rows show $p=0.025$ and $0.005$. Orange points show isolated-chunk gains, and blue circles show effective memory gains defined in Eq.~\eqref{eq:appendix-transfer-gains}. Each gain is relative to its own baseline without postselection. Points are plotted at measured acceptance rates, and lines connecting memory points guide the eye.}
\label{fig:appendix-mbqc-transfer}
\end{figure*}

Figure~\ref{fig:appendix-mbqc-transfer} shows that postselection improves both tasks, but the improvement is smaller in the assembled memory. For example, near $50\%$ acceptance at $p=0.025$, the isolated-chunk error is reduced by factors of approximately $5.1$, $6.9$, and $8.6$ for $d=5,7,9$, respectively, compared with $4.0$, $4.5$, and $4.8$ for the effective memory error. Thus, isolated-chunk performance indicates the benefit of selection but does not directly determine its magnitude in the assembled memory, where the boundary conditions and decoding task differ.

\subsection{Perfect- and noisy-readout training on the same memory task}

To assess how the isolated-chunk training task affects selection for a noisy memory, we compare FiLM models trained with perfect and noisy final readout while holding the memory evaluation fixed. The training labels are obtained by decoding isolated chunks with either perfect final readout ($p_{\mathrm{readout}}=0$) or noisy final readout ($p_{\mathrm{readout}}=p$). In both cases, the postselector observes only the $d-1$ interior detector layers of each chunk.

\begin{figure*}[t]
\centering
\includegraphics[width=\textwidth]{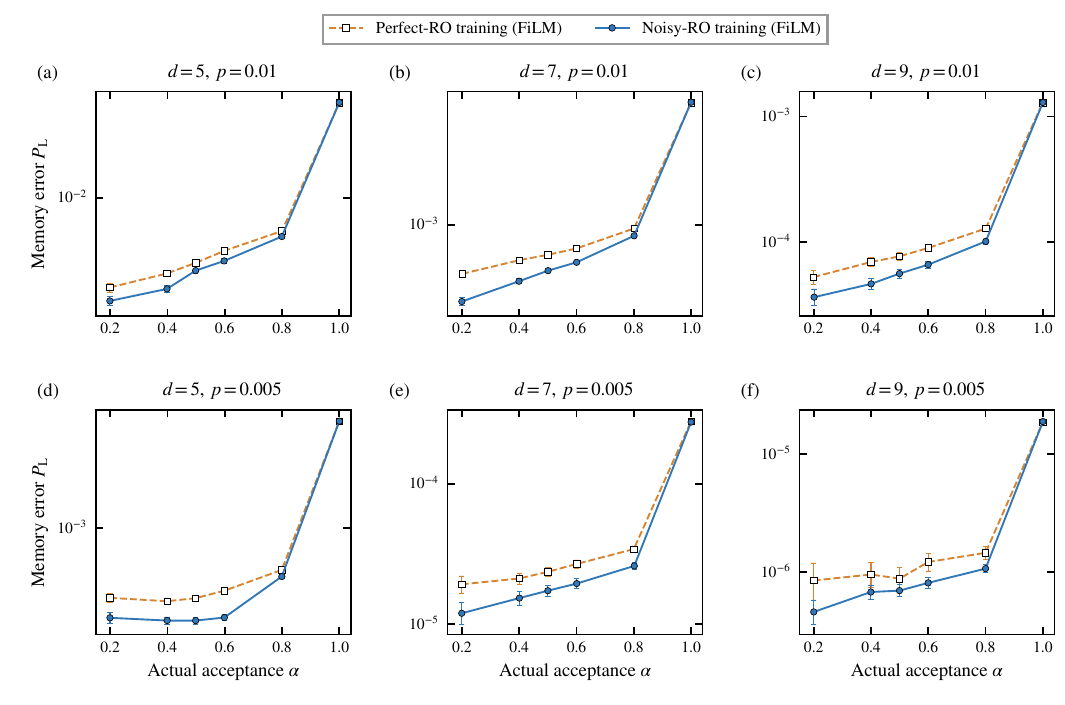}
\caption{Comparison of perfect- and noisy-readout training for postselection in a noisy ten-chunk memory. Columns show $d=5,7,9$, and rows show $p=0.01$ and $0.005$. Orange open squares denote FiLM models trained with perfect readout, and blue filled circles denote models trained with noisy readout, as used in the main text. Both are evaluated on ten-chunk memories with $p=q=p_{\mathrm{readout}}$, noisy boundaries between chunks, and joint MWPM decoding. Points show the measured memory error probabilities at the measured acceptance rates.}
\label{fig:appendix-readout-training}
\end{figure*}

Figure~\ref{fig:appendix-readout-training} shows that noisy-readout training gives lower memory errors than perfect-readout training. At $50\%$ acceptance, the errors are approximately $9\%$, $22\%$, and $27\%$ lower for $d=5,7,9$ at $p=0.01$, and $23\%$, $27\%$, and $21\%$ lower at $p=0.005$. Our interpretation is that noisy-readout training helps identify resources that remain reliable in the presence of additional noise. Although perfect readout gives a closer count of noisy boundary layers per chunk, noisy readout makes the training labels sensitive to whether errors at the final boundary cause decoding to fail. This may favor resources that are more robust to the additional noise encountered when they are used in the assembled memory.

\clearpage
\bibliographystyle{apsrev4-2}
\bibliography{references}

\end{document}